\documentclass[
  aps, prl, reprint,
  amsmath, amssymb,
  nofootinbib, superscriptaddress,
  floatfix, longbibliography
]{revtex4-2}

\usepackage{amsthm}
\usepackage{iftex}
\ifPDFTeX
  \usepackage[T1]{fontenc}
  \usepackage{newtxtext,newtxmath}
\else
  \usepackage[no-math]{fontspec}
  \usepackage[noOT1]{newtxmath}
\fi
\usepackage{microtype}

\usepackage{graphicx}
\usepackage{xcolor}
\usepackage{tikz}
\definecolor{ink}{HTML}{114F68}
\definecolor{turq}{HTML}{167C78}
\definecolor{amber}{HTML}{BE5E22}
\definecolor{negative}{HTML}{AB3548}

\newcommand{\paperTitle}{%
  Locking Two-Way Distillable Entanglement and the Secret Key Rate with One Classical Bit%
}
\usepackage[hidelinks]{hyperref}
\hypersetup{
  pdftitle  = {\paperTitle},
  pdfauthor = {Ao-Xiang Liu, Xue-Hao Yu, and Cong-Feng Qiao}
}
\usepackage{bookmark}
\usepackage[capitalise,nameinlink,noabbrev]{cleveref}

\crefname{equation}{Eq.}{Eqs.}
\Crefname{equation}{Equation}{Equations}
\crefname{figure}{Fig.}{Figs.}
\Crefname{figure}{Figure}{Figures}

\newtheoremstyle{letterresult}
  {5pt plus 1pt minus 1pt}  
  {3pt plus 1pt minus 1pt}  
  {\normalfont}             
  {}                        
  {\bfseries}               
  {.}                       
  {0.45em}                  
  {\thmname{#1}\thmnumber{ #2}\thmnote{ \normalfont\itshape(#3)}}

\theoremstyle{letterresult}
\newtheorem{theorem}{Theorem}
\newtheorem{lemma}{Lemma}
\newtheorem*{lemma*}{Lemma}

\crefname{theorem}{Theorem}{Theorems}
\crefname{lemma}{Lemma}{Lemmas}

\newcommand{\tr}{\operatorname{Tr}}
\newcommand{\F}{\mathbb F}
\newcommand{\id}{\mathbb I}
\newcommand{\ket}[1]{\lvert #1\rangle}
\newcommand{\bra}[1]{\langle #1\rvert}

\newcommand{\KD}{K_{\mathrm D}}
\newcommand{\ED}{D_{\leftrightarrow}}

\newcommand{\rate}{U_{k,\theta}}
\newcommand{\daux}{d_{\mathrm{aux}}}

\newcommand{\Sop}{\widehat S}
\newcommand{\Thatop}{\widehat T}
\newcommand{\Q}{\widehat Q}
\newcommand{\Eop}{\widehat E}
\newcommand{\Fop}{\widehat F}
\newcommand{\Wop}{\widehat W}

\newcommand{\topic}[3][1]{%
  \par\smallskip
  \pdfbookmark[#1]{#2}{#3}%
  \noindent\emph{#2.}---\ignorespaces
}

\begin{document}

\lefthyphenmin=3
\righthyphenmin=3

\title{\paperTitle}

\author{Ao-Xiang Liu}
\thanks{These authors contributed equally to this work.}
\affiliation{%
  School of Physical Sciences, University of Chinese Academy of Sciences, Beijing, China%
}

\author{Xue-Hao Yu}
\thanks{These authors contributed equally to this work.}
\affiliation{%
  School of Physical Sciences, University of Chinese Academy of Sciences, Beijing, China%
}

\author{Cong-Feng Qiao}
\email{qiaocf@ucas.ac.cn}
\affiliation{%
  School of Physical Sciences, University of Chinese Academy of Sciences, Beijing, China%
}
\affiliation{%
  ICTP-AP, University of Chinese Academy of Sciences, Beijing, China%
}

\begin{abstract}
  We study the loss of entanglement and secret key upon discarding a single qubit of a bipartite quantum state.
  We show that discarding just one classical bit per copy can reduce both two-way distillable entanglement and the secret key rate by arbitrarily large amounts while lowering the entanglement cost by less than one ebit.
  Our approach uses a binary verification test on the classical outputs of an arbitrary key distillation protocol to translate the requirements of agreement and secrecy into constraints on a single operator acting on the input.
  We further establish an error--disturbance trade-off for recovering discarded classical information by local operations and classical communication (LOCC).
  Remarkably, the relative loss of either distillation rate sets an asymptotic lower bound on the sum of the recovery error probability and the average disturbance.
  For the states we construct, the discarded bit can be inferred by LOCC with arbitrarily small error, yet requiring vanishing disturbance leaves no asymptotic advantage over random guessing.
\end{abstract}

\maketitle


\setcounter{secnumdepth}{1}
\pdfbookmark[0]{Main text}{maintext}
\pdfbookmark[1]{Introduction}{intro}

The gain in accessible information for a quantum ensemble can far exceed the number of bits supplied as classical side information.
A single bit of classical communication can unlock an arbitrarily large amount of classical correlation in a bipartite quantum state~\cite{DHL+04}.
This phenomenon, known as \emph{locking}, can occur even in separable states.
A similar effect arises in the quantification of entanglement, where the loss upon discarding a single qubit depends on the measure.
A measure is termed \emph{lockable} if this loss can be arbitrarily large~\cite{HHHO05}.
While entanglement of formation, entanglement cost, logarithmic negativity, one-way distillable entanglement~\cite{HHHO05}, and squashed entanglement~\cite{CW05} are all lockable, the relative entropy of entanglement can decrease by at most two bits~\cite{HHHO05}.

Whether distillable entanglement and the secret key rate under local operations and two-way public classical communication (two-way LOCC) are lockable is of great interest~\cite{HHHH09}.
Under two-way LOCC, Alice and Bob may exchange arbitrarily many messages, thus a loss under one-way communication may disappear once Bob can reply~\cite{BBP+96,BDS97}.
Several works have shed light on this question.
The continuity bound for distillable entanglement~\cite{SS26} still allows a loss growing logarithmically with the local dimension, whereas flower states—which lock entanglement cost~\cite{HHHO05,CW05}—yield at most one singlet per copy even before any qubit is discarded~\cite{SL26}.
Conversely, large losses are ruled out in several restricted settings.
Leaking an extra classical bit to Eve reduces the key rate by at most one bit when Alice and Bob retain their systems~\cite{CEH+07}, and discarding one of Alice's qubits incurs a bounded key loss for maximally correlated and irreducible private states~\cite{HSK+21}.
More generally, either rate drops by at most twice the discarded qubit's entropy if the initial rate equals the reverse coherent information~\cite{Tit26} or the remaining state is separable~\cite{Rub26}, while knowing which of two pure states was prepared unlocks at most one ebit.
Gour~\cite{Gou07} asked whether this bound extends to mixed states.
These results leave open the possibility of an arbitrarily large loss in either rate upon discarding a single qubit.

In this paper, we show that two-way distillable entanglement and the secret key rate can both be locked by the same classical bit.
Our proof relies on a binary verification test constructed on the classical outputs of any candidate key distillation protocol.
The induced operator on the input inherits constraints from the LOCC structure of the protocol, the key length, and the security requirement.
These common constraints allow us to bound the secret key rate without specifying a particular distillation protocol.
We apply this approach to a family of states in which Alice holds a classical bit identifying which of two equally likely mixed states she shares with Bob.
Either state can be reversibly converted by LOCC into the same number of singlets.
Alice can announce this bit publicly—even to Eve—without losing an ebit or a secret bit.
Yet discarding one bit per copy lowers the entanglement cost by less than one ebit while allowing both distillable rates to fall arbitrarily far below the initial singlet yield.

We also investigate the trade-off between the error probability in recovering discarded classical information by LOCC and the disturbance to the shared state.
Remarkably, the relative loss of either distillation rate sets an asymptotic lower bound on the sum of error and disturbance.
For the states we construct, Alice and Bob can infer the discarded bit by LOCC with arbitrarily small error, yet requiring vanishing disturbance leaves them asymptotically no better than random guessing.

\topic{From protocols to operators}{test}
Consider Alice and Bob sharing $n$ copies of a bipartite state $\rho$, with Eve holding a purification.
Through two-way LOCC, Alice and Bob aim to obtain identical keys $X=Y$ from an alphabet of size $M$ that are uniformly distributed and independent of both Eve's system and the public transcript $T$.
The distillable key $K_{\mathrm D}(\rho)$ is the supremum of rates $r=(\log M)/n$ achievable with vanishing error as $n\to\infty$~\cite{HHHO09}.

An upper bound on $K_{\mathrm D}(\rho)$ must allow collective operations on arbitrarily many copies and any number of rounds of public communication.
We therefore translate the requirements of key distillation into constraints on a single operator for each protocol.
For any two-way LOCC protocol $\mathcal P$ producing $XYT$, we consider a binary test $\{Q,I-Q\}$ on these outputs.
Given any input $\xi$, the acceptance probability is the expectation value of the induced operator $\widehat Q$,
\begin{equation}
  \label{eq:pullback}
  \widehat Q = \mathcal P^\dagger(Q), \qquad \operatorname{Tr}[Q\mathcal P(\xi)] = \operatorname{Tr}(\widehat Q\xi).
\end{equation}
Since $XYT$ is classical, the test requires only public communication.
Thus $\{\widehat Q,I-\widehat Q\}$ is an LOCC measurement, and both effects have positive partial transpose (PPT)~\cite{DLT02}.
Here $\Gamma$ denotes partial transposition on Bob's systems.

To relate $\widehat Q$ to the key length $\log M$, we run the same protocol on the maximally mixed state $\omega^{\otimes n}$, where $\omega=I_N/N$ and $N$ is the dimension of one copy.
The acceptance probability is then $\operatorname{Tr}(\widehat Q)/N^n$.
Since Alice and Bob still share a product state conditioned on each public history, the resulting distribution $P_0$ satisfies
\begin{equation}
  \label{eq:factor}
  P_0(x,y\mid T) = P_0(x\mid T)P_0(y\mid T).
\end{equation}
Public communication alone can guarantee $X=Y$ for any input.
Since an ideal key must also be unpredictable from $T$, we further constrain the predictability of $X$ under $P_0$.
Adapting the conditional independence test of Tyagi and Watanabe~\cite{TW15}, we choose $Q$ to represent the event
\begin{equation}
  \label{eq:accept}
  X = Y = x, \qquad P_0(X=x\mid T) \leq L/M,
\end{equation}
where $L>1$ is a free parameter.

\begin{lemma}
  \label{lem:test}
  \itshape
  For any $L>1$, every two-way key distillation protocol on $\rho^{\otimes n}$ with key alphabet size $M$ and error $\varepsilon$ induces a binary test with $0\leq\widehat Q,\widehat Q^\Gamma\leq I$ and
  \begin{equation}
    \label{eq:test}
    t=\tr(\widehat Q\omega^{\otimes n})\leq L/M, \ p=\tr(\widehat Q\rho^{\otimes n})\geq 1-\varepsilon-1/L.
  \end{equation}
  Here $\varepsilon$ is the trace distance from the ideal output, including Eve's system and $T$.
\end{lemma}

For the maximally mixed input, \cref{eq:factor} gives $P_0(X=y\mid T,Y=y)=P_0(X=y\mid T)$. Since the test rejects whenever this probability exceeds $L/M$, we obtain $t\leq L/M$.
For each $T$, fewer than $M/L$ values of $X$ violate the threshold.
The rejection probability is therefore at most $1/L$ for an ideal key and at most $1/L+\varepsilon$ for the actual output on $\rho^{\otimes n}$.
Although different protocols may induce different operators $\widehat Q$, the constraints in Lemma 1 are common to all of them.
We can thus bound the key rate by establishing a relation between $p$ and $t$ valid for all binary PPT tests.

For any achievable rate $r$, there exists a sequence of protocols with $\liminf_{n\to\infty}(\log M_n)/n\geq r$
and $\varepsilon_n\to0$.
Taking $L=n+1$ in \cref{eq:test} gives
\begin{equation}
  \label{eq:asymptotic}
  p_n \geq 1 - \varepsilon_n - \frac{1}{n+1} \to 1, \qquad t_n \leq \frac{n+1}{M_n}.
\end{equation}
The achievable key rate is thus limited by how rapidly $t_n$ can decay while $p_n$ approaches unity.
For the states constructed below, we will show that every sequence of binary PPT tests with $p_n\to1$ satisfies
\begin{equation}
  \label{eq:target}
  p_n \leq 2^{n\alpha}t_n^\beta
\end{equation}
for sufficiently large $n$, with constants $\alpha,\beta>0$ independent of the protocol.
Any rate $r>\alpha/\beta$ would then force $p_n\to0$, a contradiction.
Let $D_{\leftrightarrow}(\rho)$ denote the optimal asymptotic rate of Bell-pair distillation by two-way LOCC.
Since each distilled Bell pair yields one secret bit, we obtain
\begin{equation}
  \label{eq:keybound}
  D_{\leftrightarrow}(\rho) \leq K_{\mathrm D}(\rho) \leq \frac{\alpha}{\beta}.
\end{equation}

\begin{figure}[!t]
  \centering
  \begin{tikzpicture}[x=5.0mm, y=5.0mm]
    \foreach \panel/\lbl in {0/{Flag $0$},1/{Flag $1$},2/{Flag discarded}} {
      \begin{scope}[shift={({6.15*\panel},0)}]
        \node[font=\footnotesize] at (2,4.68) {\lbl};
        \fill[ink!6] (0,0) rectangle (4,4);
        \ifcase\panel
          \fill[turq!55] (0,2) rectangle (4,3);
        \or
          \fill[amber!60] (1,0) rectangle (2,4);
        \or
          \fill[turq!28]  (0,2) rectangle (4,3);
          \fill[amber!30] (1,0) rectangle (2,4);
          \fill[ink]      (1,2) rectangle (2,3);
          \node[text=white, inner sep=0pt, font=\scriptsize]
            at (1.5,2.5) {$1/4$};
          \foreach \xx/\yy in {0/2,2/2,3/2,1/0,1/1,1/3} {
            \node[inner sep=0pt, font=\scriptsize]
              at (\xx+.5,\yy+.5) {$1/8$};
          }
        \fi
        \draw[white, step=1, line width=.55pt] (0,0) grid (4,4);
        \draw[ink!50, line width=.35pt] (0,0) rectangle (4,4);
        \ifnum\panel=0
          \node[left, inner sep=2pt] at (0,2.5) {\small $h$};
        \fi
        \ifnum\panel=1
          \node[below, inner sep=2pt] at (1.5,0) {\small $h$};
        \fi
      \end{scope}
    }
  \end{tikzpicture}
  \caption{%
    \label{fig:grid}%
    Row and column encoding for one Bell pair and a fixed Pauli error $h$.
    Each square represents a joint eigenspace.
    The flag selects a uniform distribution over row $h$ (left) or column $h$ (center).
    In the equal mixture (right), each branch contributes $1/8$ to the dark square, where both coordinates give $h$.
    Concentrating all the weight at this intersection for each $h$ gives $\tau$ in \cref{eq:tau}.%
  }
\end{figure}
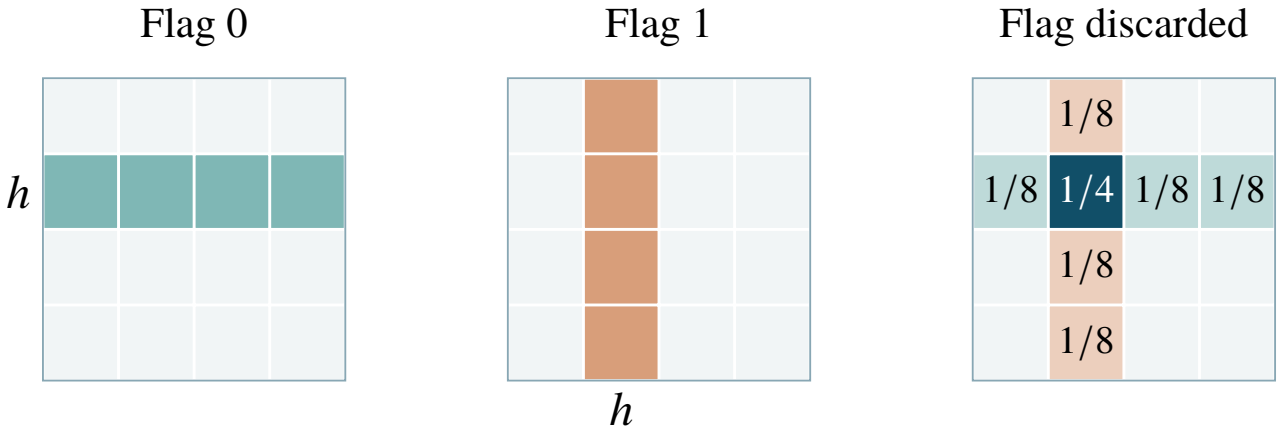

\topic{Row and column encoding}{state}
The key idea is to encode a random Pauli error in an auxiliary system shared by Alice and Bob, with the classical bit determining which of two measurements reveals the error.

Let us consider $k$ Bell pairs, denoted by $\Phi_d$ with $d=2^k$.
A uniformly random Pauli operator $\bigotimes_{i=1}^k X^{x_i}Z^{z_i}$ is applied to Bob's qubits, where $x_i,z_i\in\{0,1\}$ indicate bit and phase flips on the $i$th qubit, respectively.
This transforms $\Phi_d$ into one of $q=d^2$ orthogonal Bell states $B_h$, labeled by $h=(x,z)\in\mathbb F_2^{2k}$.

To encode $h$, we introduce two commuting projective measurements $\{P_j\}$ and $\{R_l\}$ on a $\daux$-dimensional auxiliary system, each individually implementable by LOCC in a product basis.
Their joint eigenspaces form a $q\times q$ array, with $P_j$ and $R_l$ projecting onto the $j$th row and $l$th column, respectively (\cref{fig:grid}).
We require all cells to have equal dimension,
\begin{equation}
  \label{eq:overlap}
  \operatorname{Tr}P_j = \operatorname{Tr}R_l = \daux/q, \qquad \operatorname{Tr}(P_jR_l) = \daux/q^2.
\end{equation}
A uniformly random classical bit $C$, held by Alice, determines whether the auxiliary system is prepared in the maximally mixed state on row $h$ or column $h$.
The two corresponding states are
\begin{equation}
  \label{eq:conditional}
  \sigma_0 = \frac{1}{\daux}\sum_h B_h \otimes P_h, \qquad \sigma_1 = \frac{1}{\daux}\sum_h B_h \otimes R_h.
\end{equation}
Before and after discarding $C$, Alice and Bob therefore share
\begin{equation}
  \label{eq:branches}
  \Omega = \frac{1}{2}\sum_{c=0}^1 |c\rangle\langle c|_C \otimes \sigma_c, \qquad \rho = \operatorname{Tr}_C\Omega,
\end{equation}
respectively, where $A$ and $B$ include the auxiliary systems held by Alice and Bob.

By publicly announcing $C$, Alice enables both parties to measure the appropriate coordinate and identify $h$, allowing Bob to reverse the Pauli error and recover $\Phi_d$.
Conversely, starting from $\Phi_d$, they can prepare $\Omega$ by publicly sampling $c$ and $h$, applying the corresponding Pauli error, and preparing a uniformly chosen product basis vector in the selected row or column.
Thus, $\Omega$ and $\Phi_d$ are interconvertible by LOCC, implying $D_{\leftrightarrow}(\Omega)=K_{\mathrm D}(\Omega)=k$.

If both coordinates could be measured jointly by LOCC, the outcome $(j,l)$ would restrict the Pauli error to $h\in\{j,l\}$, allowing hashing to recover at least $k-1$ ebits per copy~\cite{DW05}. Our encoding exploits complementarity under LOCC~\cite{OHH+03} using six-qubit blocks, with three qubits per party. On each block, we introduce two commuting observables $\Sop,\Thatop$ for row and column readout, respectively. Alice and Bob can measure either observable by comparing local Pauli outcomes. On each side, the excitation parity encodes a logical qubit. The product $\Wop=\Sop\Thatop$ swaps these logical qubits and permutes the basis states of the remaining four qubits, precluding a joint LOCC measurement (End Matter).

The auxiliary system consists of $m$ such blocks and two $2k$-bit registers $A_0,A_1$ held by Alice. For $C=0$, each block is independently sampled from a uniform distribution over a product eigenbasis of $\Sop$. Writing $(-1)^{s_i}$ for the eigenvalue on block $i$, Alice uses a binary linear map $H_0:\F_2^m\to\F_2^{2k}$ to encode $h$ as $h+H_0s$ in $A_0$, while $A_1$ holds an independent uniform string. Measuring $\Sop$ on all blocks reveals $s$, allowing Alice to recover $h$ from $A_0$. For $C=1$, the registers exchange roles, with $(\Thatop,H_1)$ replacing $(\Sop,H_0)$.

We now seek to establish an upper bound below $k$ on the secret key rate after discarding $C$. Since either $\sigma_0$ or $\sigma_1$ alone yields $k$ Bell pairs, we exploit the geometric structure of their mixture $\rho$. For a given Pauli error $h$, the state $\sigma_0$ fixes the row at $h$ while leaving the column uniformly distributed, and $\sigma_1$ does the converse. To cancel the dependence of both marginals on $h$ simultaneously, we introduce the state supported at the intersections in \cref{fig:grid},
\begin{equation}
  \label{eq:tau}
  \tau = \frac{q}{\daux}\sum_h B_h \otimes P_hR_h.
\end{equation}
Subtracting $\tau$ from $2\rho=\sigma_0+\sigma_1$ makes both the row and column marginals uniform for each $h$.
With $N=q\daux$, we obtain
\begin{equation}
  \label{eq:relation}
  \widehat E=\omega-(2\rho-\tau)^\Gamma =\frac{q}{\daux}\sum_h B_h^\Gamma \otimes [(P_h-\tfrac Iq)(R_h-\tfrac Iq)]^\Gamma.
\end{equation}
For any single-copy PPT test, taking the trace of \cref{eq:relation} against $\widehat Q^\Gamma$ and using $0\leq\widehat Q,\widehat Q^\Gamma\leq I$ gives
\begin{equation}
  \label{eq:single}
  t=2p-\tr(\widehat Q\tau)+\tr(\widehat Q^\Gamma\widehat E) \geq 2p-1-\|\widehat E\|_1.
\end{equation}
Thus, when $\|\widehat E\|_1$ is small, any PPT test that accepts $\rho$ with high probability must do the same for the maximally mixed state.

\begin{theorem}
  \label{thm:locking}
  \itshape
  For any $k$ and $0<\theta<1/3$, there exist row and column measurements satisfying \cref{eq:overlap} for which
  \begin{align}
    \ED(CA:B)_\Omega &= \KD(CA:B)_\Omega = k, \label{eq:before} \\
    \ED(A:B)_\rho &\le \KD(A:B)_\rho \le \rate, \label{eq:after}
  \end{align}
  where $\rate=[\tfrac13\log g+\log(1+1/d)]/(1-\theta)$ with ${g=3d^2+3d+1}$.
  For fixed $\theta$, the construction requires $O(k)$ qubits per party and $\rate/k\to 2/[3(1-\theta)]$ as $k\to\infty$.
  Thus, a single classical bit per copy can lock any fixed fraction below one third of both rates.
\end{theorem}

Here the bit $C$ is chosen independently for each copy.
If all copies shared the same bit, it could be learned by sacrificing a vanishing fraction of the copies, preserving the asymptotic yield of $k$ Bell pairs per copy.

\topic{Key rate bound}{keybound}
We now prove \cref{thm:locking} by establishing a bound of the form \cref{eq:target} for collective PPT tests. The difficulty is that these tests act on $\rho^{\otimes n}$, whereas the cancellation in \cref{eq:relation} involves the single-copy operator $2\rho-\tau$.

To proceed, we introduce an auxiliary block matrix
\begin{equation}
  \label{eq:rotate}
  \boldsymbol{W} = \frac{1}{3}
    \begin{pmatrix}
      2\rho - \tau             & \sqrt{2}(\rho + \tau) \\
      \sqrt{2}(\rho + \tau)    & \rho - 2\tau
    \end{pmatrix}.
\end{equation}
The original state is recovered exactly as $\rho=\bra{u}\boldsymbol{W}\ket{u}$ for $\ket{u}=(\sqrt{2/3},\sqrt{1/3})^{\top}$. Exploiting the cancellation in the upper left block of $\boldsymbol{W}$, we obtain $\pm\boldsymbol{W}^\Gamma\leq\operatorname{diag}(1,g)\otimes(\omega+\Fop)$ for any positive operator $\Fop$ satisfying $\pm\Eop\leq\Fop$. Projecting the $n$-fold tensor product bound onto $\ket{u}^{\otimes n}$ yields $\pm(\rho^\Gamma)^{\otimes n} \leq \big((2+g)/3\big)^n(\omega+\Fop)^{\otimes n}$. Since $\log\big((2+g)/3\big)>k$, this bound is insufficient to establish locking.

A tighter bound follows by examining the distribution of the auxiliary indices. In the $n$-fold tensor product of $\operatorname{diag}(1,g)=\ket{0}\bra{0}+g\ket{1}\bra{1}$, each binary string $x\in\mathbb F_2^n$ contributes a factor $g^{|x|}$, where $|x|$ denotes its Hamming weight. The distribution of $|x|$ induced by $\ket{u}^{\otimes n}$ is concentrated around $n|\langle1|u\rangle|^2=n/3$, with standard deviation $O(\sqrt n)$. We therefore truncate the expansion of $\ket{u}^{\otimes n}$ to strings with $|x|\leq\ell=\lfloor n/3+n^{2/3}\rfloor$ and renormalize the resulting vector. Projecting $\boldsymbol{W}^{\otimes n}$ onto this truncated vector yields a Hermitian approximation to  $\rho^{\otimes n}$ with vanishing trace-norm error, while limiting the contribution of the auxiliary indices to $g^\ell$. For any collective PPT test, we thus obtain
\begin{equation}
  \label{eq:cut}
  p_n \le g^\ell \tr[\Q_n^\Gamma(\omega+\Fop)^{\otimes n}] + o(1).
\end{equation}

If the cancellation were exact, we could set $\Fop=0$, and the trace in \cref{eq:cut} would reduce to $t_n$, limiting the key rate to $\tfrac13\log g=2k/3+O(1)$. For imperfect cancellation, we bound the same trace in terms of $t_n$ by requiring
\begin{equation}
  \label{eq:error}
  \tr\Fop \le d^{5-6/\theta}, \qquad
  \|\Fop^\Gamma\|_\infty \le d^5/N.
\end{equation}
The first bound controls the size of the remainder, while the second preserves the dependence on $t_n$ when we move the partial transpose from the test to the input. Interpolating term by term in \cref{eq:cut} gives
\begin{equation}
  \label{eq:converse}
  p_n \le g^\ell (1+1/d)^n t_n^{1-\theta} + o(1).
\end{equation}
Since $\ell/n\to1/3$, this yields \cref{eq:target} for $p_n\to1$ and hence $\KD(\rho)\le\rate$ by \cref{lem:test}. The same truncation also bounds the distillable entanglement $D_{\mathrm{PPT}}$ under completely PPT-preserving operations~\cite{Rai01}. In this case, the first bound in \cref{eq:error} alone suffices to obtain
\begin{equation}
  D_{\mathrm{PPT}}(\Omega) = k, \quad
  D_{\mathrm{PPT}}(\rho) \leq \frac{1}{3}\log g + \log(1+1/d).
\end{equation}
Thus, even under this larger class of operations, discarding $C$ locks at least $k/3-O(1)$ ebits per copy.

For our encoding, the row and column projectors can be expanded in observables acting as $\Sop$ and $\Thatop$, respectively, on subsets of blocks selected by $H_0$ and $H_1$. On each block shared by the two subsets, their product $\Wop=\Sop\Thatop$ satisfies $\|\Wop^\Gamma\|_1/64=1/2$ and $\|(|\Wop^\Gamma|)^\Gamma\|_\infty=1$. Each shared block thus halves the corresponding contribution to $\tr\Fop$ without increasing the upper bound on $\|\Fop^\Gamma\|_\infty$. The probability of sharing a block is $1/4$ if each map selects each block independently with probability $1/2$, giving a mean factor of $7/8$ per block. Choosing $m=O(k)$ sufficiently large, we obtain $\mathbb E\tr\Fop=d(q-1)^2(7/8)^m\leq d^{5-6/\theta}$, while the second bound in \cref{eq:error} holds for every pair of maps, as shown in End Matter.

\topic{Label recovery and disturbance}{disturbance}
Although discarding $C$ reduces both distillation rates, Alice and Bob can infer its value by LOCC from a single copy of $\rho$ with error probability $1/(2d)$, which vanishes as $k\to\infty$.
If they could also leave the shared state essentially unchanged, they could use the recovered information to distill entanglement or secret key at nearly the original rates.

We quantify the trade-off between recovery error and disturbance for an arbitrary finite ensemble of bipartite states $\{p_x,\sigma_x\}$.
With Alice holding the classical label $x$ in register $C$, the joint states before and after discarding $C$ are given by $\Omega=\sum_xp_x\ket{x}\bra{x}_C\otimes\sigma_x$ and $\rho=\tr_C\Omega$, respectively.
Each input may itself consist of a block of independent copies, in which case $x$ denotes the entire label string.
Alice and Bob attempt to recover the label using an LOCC channel $\mathcal R$ that measures $\rho$, records their guess $\widehat X$ in $C$, and returns the postmeasurement quantum systems.
We define the error probability and average disturbance as
\begin{equation}
  \label{eq:dist}
  p_{\mathrm{err}} = \Pr(\widehat X\ne X), \quad \delta = \frac{1}{2}\sum_x p_x \big\|\widetilde\sigma_x - \sigma_x\big\|_1,
\end{equation}
where $\widetilde\sigma_x$ denotes the postmeasurement state conditioned on the original label $X=x$.

We compare the performance of an arbitrary LOCC distillation protocol $\Lambda$ with the original label and with the recovered label.
For any fixed binary test $\{Q,I-Q\}$ on the output of $\Lambda$, \cref{eq:pullback} gives the respective acceptance probabilities
\begin{equation}
  \label{eq:acceptance}
  f(\Omega) = \tr[\Lambda^\dagger(Q)\Omega], \quad f(\rho) = \tr[\Lambda^\dagger(Q)\mathcal R(\rho)].
\end{equation}
The recovery error and average disturbance jointly bound the loss in acceptance probability,
\begin{equation}
  \label{eq:verificationtrade}
  p_{\mathrm{err}} + \delta \geq f(\Omega) - f(\rho).
\end{equation}

For entanglement distillation ($R=\ED$), we verify $m$ Bell pairs using the projector $Q=\Phi_{2^m}$, whereas for key distillation ($R=\KD$), we use the acceptance operator of a privacy test for $m$ private bits~\cite{HHHO09,WTB17}.
In both cases, the acceptance probability after label recovery provides a lower bound on the achievable rate,
\begin{equation}
  \label{eq:yieldtest}
  R(\rho) \geq mf(\rho) - O(\log m).
\end{equation}
The rate guaranteed by \cref{eq:yieldtest} is achievable by a simple LOCC strategy.
Alice and Bob repeat the recovery and distillation procedure on independent inputs.
Depending on the task, they compare either local outcomes of $\lceil\log m\rceil$ qubit pairs or $\lceil\log m\rceil$-bit hashes of their key strings, then distill from the accepted outputs \mbox{(see Supplemental Material)}.

Suppose that access to the original label allows asymptotically optimal distillation, with $m/R(\Omega)\to1$ and $f(\Omega)\to1$ as $m\to\infty$.
Combining \cref{eq:verificationtrade,eq:yieldtest}, we obtain for any LOCC recovery channel
\begin{equation}
  \label{eq:ratetrade}
  p_{\mathrm{err}} + \delta \geq \frac{R(\Omega) - R(\rho)}{R(\Omega)} - o(1).
\end{equation}
If the recovery error is required to vanish, the relative loss of either distillation rate sets an asymptotic lower bound on the average disturbance.
Conversely, requiring vanishing disturbance limits the accuracy of label recovery.
For a single copy of our row and column encoding, let $\sigma_0$ and $\sigma_1$ have arbitrary prior probabilities $p$ and $1-p$.
Applying \cref{eq:verificationtrade} with the Bell test $Q=\Phi_d$ gives the asymptotically tight bound
\begin{equation}
  \label{eq:priortrade}
  p_{\mathrm{err}} + \delta \geq \min\{p,1-p\} - o(1),\quad k\to\infty.
\end{equation}
Guessing the more likely label without any measurement leaves the state undisturbed and achieves $p_{\mathrm{err}}=\min\{p,1-p\}$.
For $p=1/2$, vanishing disturbance thus leaves Alice and Bob with no asymptotic advantage over random guessing.

\topic{Discussion}{forgetting}
We have shown that a single classical bit per copy can lock both two-way distillable entanglement and the secret key rate.
In our construction, Alice and Bob can infer the discarded bit by LOCC with vanishing error, while the losses in both distillation rates grow without bound in the same limit.

The results highlight the role of verification in the analysis of distillation protocols.
By translating the requirements of key distillation into constraints on a single operator, we circumvent the need to analyze individual protocols when deriving an upper bound on the secret key rate.
We further relate the acceptance probability of a verification test to the achievable distillation rate, thereby establishing a quantitative connection between locking and the error--disturbance trade-off.
An interesting question is to identify other distillation tasks for which the defining properties of the target state can be translated into useful constraints on the induced verification operator.

Our construction also illustrates the impact of losing a single classical bit on the reversibility of entanglement manipulation.
The classical bit need not be secret.
Alice may disclose it even to Eve without reducing either distillation rate.
Its value lies in specifying how the shared quantum state should be measured.
With the classical bit, Alice and Bob can recover all $k$ Bell pairs required to prepare the state.
Discarding it reduces the entanglement cost by less than one ebit, yet opens a gap between entanglement cost and distillable entanglement that grows linearly with $k$.

Even without the bit, Alice and Bob can recover asymptotically half the original singlet yield by always measuring the row, correcting accordingly, and using classical feedback to select the copies for distillation (see Supplemental Material).
Whether this fraction is optimal for our construction, and more generally what fraction of either distillation rate can be locked by a single classical bit, remain open questions.

\topic{Acknowledgments}-
This work was supported in part by the National Natural Science Foundation of China (NSFC) under Grants No.~12475087 and No.~12235008.


\bookmarksetup{startatroot}
\nocite{MS26,MPS26,VP98,DHR02,HOSS04}
%


\clearpage
\bookmarksetup{startatroot}
\section*{End Matter}

\subsection*{A. Collective tests and the secret key rate}

\setcounter{equation}{0}
\renewcommand{\theequation}{A\arabic{equation}}
\renewcommand{\theHequation}{A.\arabic{equation}}

\topic[3]{A bound for one copy}{onecopy}
We first establish \cref{eq:cut} for $\pm\Eop\le\Fop$ and then derive \cref{eq:converse} under the two conditions in \cref{eq:error}.
Part~B constructs such an operator.

Write $H=\omega+\Fop$ and $B=(2\rho-\tau)^\Gamma=\omega-\Eop$.
Since $\pm\Eop\le\Fop$, we have $\pm B\le H$.
We also have $\pm\rho^\Gamma\le d\omega\le dH$.
Indeed, $\pm B_h^\Gamma\le\id_q/d$ for each Bell projector.
The row and column projectors remain positive under partial transposition, and each family sums to the identity.
Applying these facts to \cref{eq:conditional,eq:branches} gives the claimed bound.

The auxiliary index in \cref{eq:rotate} is untouched by $\Gamma$.
Let $\ket v=(\ket0-\sqrt2\ket1)/\sqrt3$, $U=\ket u\bra u$, and $V=\ket v\bra v$.
Then
\begin{align}
  \boldsymbol{W}         &= U \otimes \rho - V \otimes \tau, \nonumber \\
  \boldsymbol{W}^\Gamma  &= A \otimes \rho^\Gamma + V \otimes B, \quad
    A = \begin{pmatrix}
      0        & \sqrt{2} \\
      \sqrt{2} & -1
    \end{pmatrix}.
    \label{eq:decomp}
\end{align}
Here $A=U-2V$.
Its vanishing upper left entry expresses the cancellation in \cref{eq:relation}.
We claim that
\begin{equation}
  \label{eq:indexbound}
  \pm\boldsymbol{W}^\Gamma \le L \otimes H, \qquad L = \ket{0}\bra{0} + g\ket{1}\bra{1}.
\end{equation}
To include the off-diagonal terms, put $C_*=L-V$.
Both matrices $C_*\pm dA$ have upper left entry $2/3$ and
\begin{equation*}
  \det(C_* \pm dA) = \tfrac{2}{3}(g - 1 - 3d^2 \mp 3d).
\end{equation*}
With $g=3d^2+3d+1$ the determinants are $0$ and $4d$, so both matrices are positive semidefinite.
For $s=\pm1$,
\begin{align*}
  L \otimes H + s\boldsymbol{W}^\Gamma &= V \otimes (H + sB) \\
  &\quad + \tfrac{1}{2}\sum_{\nu=\pm1} (C_* + \nu dA) \otimes (H + s\nu\rho^\Gamma/d).
\end{align*}
Every tensor factor on the right is positive semidefinite, proving \cref{eq:indexbound}.

\topic[3]{Truncation on the auxiliary indices}{truncation}
Let $\Pi_\ell$ project onto the binary strings of length $n$ with at most $\ell$ ones.
Put
\begin{equation*}
  b = \|\Pi_\ell\ket{u}^{\otimes n}\|^2, \qquad \ket{w} = b^{-1/2}\Pi_\ell\ket{u}^{\otimes n}.
\end{equation*}
Here $b=\Pr\{\mathrm{Bin}(n,1/3)\le\ell\}$ tends to one, since $\ell=\lfloor n/3+n^{2/3}\rfloor$ exceeds the mean by more than any fixed multiple of the standard deviation for sufficiently large $n$.

Take the matrix element over the auxiliary indices only, $Z_\ell=\bra w\boldsymbol{W}^{\otimes n}\ket w$.
In the $u,v$ basis each diagonal block of $\boldsymbol{W}^{\otimes n}$ is a tensor product of $\rho$ and $-\tau$ and has trace norm one.
The weight of the all-$u$ block is $|\langle u^{\otimes n}|w\rangle|^2=b$.
The remaining weights sum to $1-b$, so
\begin{equation}
  \label{eq:truncerr}
  \|Z_\ell - b\rho^{\otimes n}\|_1 \le 1-b, \qquad \|Z_\ell - \rho^{\otimes n}\|_1 \le 2(1-b).
\end{equation}
The operator $Z_\ell$ need not be a state.
The trace norm estimate suffices for every test effect.

\topic[3]{From one copy to a collective test}{manytests}
To bound $Z_\ell^\Gamma$, recall that $\pm X\le Y$ with $Y>0$ implies $\|Y^{-1/2}XY^{-1/2}\|_\infty\le1$.
Taking tensor powers and undoing the conjugation gives $\pm X^{\otimes n}\le Y^{\otimes n}$.
Applying this observation to \cref{eq:indexbound} and grouping the auxiliary indices yields
\begin{equation}
  \label{eq:compression}
  \pm Z_\ell^\Gamma \le \bra{w}L^{\otimes n}\ket{w} H^{\otimes n} \le g^\ell H^{\otimes n},
\end{equation}
since $L^{\otimes n}$ has eigenvalue $g^j$ on a string with $j$ ones.
As $0\le\Q_n\le\id$ and $\Q_n^\Gamma\ge0$,
\begin{align}
  p_n &\le 2(1-b) + \tr(\Q_n Z_\ell) \nonumber \\
  &\le 2(1-b) + g^\ell \tr(\Q_n^\Gamma H^{\otimes n}). \label{eq:blockrate}
\end{align}
Since $b\to1$, this proves \cref{eq:cut}.
For $\Eop=0$ one can take $\Fop=0$, giving $p_n\le 2(1-b)+g^\ell t_n$ since $\omega^\Gamma=\omega$.

\topic[3]{Retaining the white-noise probability}{averaging}
In the expansion of $H^{\otimes n}$, let $X_J$ denote the term with $\Fop$ on sites in $J$ and $\omega$ elsewhere.
Set $j=|J|$ and $a_J=\tr(\Q_n^\Gamma X_J)$.
Positivity and $\Q_n^\Gamma\le\id$ give
\begin{equation*}
  0 \le a_J \le (\tr\Fop)^j \le d^{(5-6/\theta)j}.
\end{equation*}
Moving the partial transpose onto $X_J$ and using $\tr\Q_n=N^n t_n$ gives a second estimate,
\begin{equation*}
  a_J = \tr(\Q_n X_J^\Gamma) \le N^n t_n \|X_J^\Gamma\|_\infty \le t_n d^{5j}.
\end{equation*}
These bounds hold even if $\Fop^\Gamma$ has negative eigenvalues.
Their weighted geometric mean gives
\begin{equation*}
  a_J \le d^{(5-6/\theta)j\theta}(t_n d^{5j})^{1-\theta} = d^{-j}t_n^{1-\theta}.
\end{equation*}
Summing over the $\binom nj$ subsets of each size in \cref{eq:blockrate} gives the finite-$n$ bound
\begin{equation}
  \label{eq:finite}
  p_n \le 2(1-b) + g^\ell(1+1/d)^n t_n^{1-\theta}.
\end{equation}
Since $b\to1$, this proves \cref{eq:converse} uniformly over the tests.
For $p_n\to1$, eventually $2(1-b)\le p_n/2$.
Moving this term to the left of \cref{eq:finite} proves \cref{eq:target} with $\beta=1-\theta$ and any $\alpha>\frac13\log g+\log(1+1/d)$.

\topic[3]{Key length}{keylength}
\Cref{lem:test} with threshold parameter $n+1$ gives $t_n\le(n+1)/M_n$ for a key alphabet of size $M_n$.
Taking logarithms at fixed $k,\theta$ yields
\begin{equation*}
  \limsup_{n\to\infty}\frac{\log M_n}{n} \le \frac{\tfrac{1}{3}\log g + \log(1+1/d)}{1-\theta} = \rate.
\end{equation*}

\subsection*{B. The six-qubit observables and the encoding}

\setcounter{equation}{0}
\renewcommand{\theequation}{B\arabic{equation}}
\renewcommand{\theHequation}{B.\arabic{equation}}

\topic[3]{Two commuting observables}{shifts}
Let $a,b\in\F_2^3$ label Alice's and Bob's computational basis states.
For a binary linear map $L$ on $\F_2^3$, define the permutation
\begin{equation}
  \label{eq:commonshift}
  U_L\ket{a,b} = \ket{a+L(a+b),\,b+L(a+b)}.
\end{equation}
The sum $a+b$ is invariant under this shift.
Thus $U_L U_K=U_{L+K}$ and $U_L^2=\id$.
We split the cyclic shift of three bits into the two maps
\begin{equation}
  \label{eq:twoshifts}
  L_0 z = (0,z_1,z_2), \qquad L_1 z = (z_3,0,0)
\end{equation}
and take $\Sop=U_{L_0}$ and $\Thatop=U_{L_1}$.
These are commuting Hermitian unitaries.

\topic[3]{Reading either observable}{localread}
To measure $\Thatop$, compare the third qubits in the $Z$ basis.
If the outcomes agree, the eigenvalue is $+1$.
Otherwise the first qubits flip, so the parties multiply their local $X$ outcomes on these qubits.
For $\Sop$, measure the first qubits in the $Z$ basis and the third in the $X$ basis.
Let $(-1)^u$ and $(-1)^r$ be the respective products of Alice's and Bob's outcomes.
By \cref{eq:twoshifts}, both middle bits flip by $u$ and the flips of the third bits contribute the phase $(-1)^{r(a_2+b_2)}$.
The conditional observable on the middle pair is therefore
\begin{equation*}
  (X^u Z^r)_A \otimes (X^u Z^r)_B.
\end{equation*}
For $(u,r)=(0,0)$ the outcome is $+1$.
For $(1,0)$ or $(0,1)$ the parties multiply their local $X$ or $Z$ outcomes, respectively.
For $(1,1)$ they take the negative of the product of their $Y$ outcomes, since $XZ=-iY$.

Completing any unused local measurements in a fixed basis gives an orthonormal product eigenbasis for each observable.
Complex conjugation of Bob's vectors preserves orthonormality of each such basis.
Thus $\Sop^\Gamma$ and $\Thatop^\Gamma$ are also unitary.

\topic[3]{The swap in the product}{swapfactor}
The product $\Wop=U_J$ has $J=L_0+L_1$.
Write $a=p(a)(1,1,1)+a_{\rm e}$, where $p(a)=a_1+a_2+a_3$ and $a_{\rm e}$ lies in the even-parity plane $V$.
Do the same for $b$.
This local permutation of basis states separates the parity qubit from two qubits labeling $V$.
The shift $J$ preserves $V$ and fixes $(1,1,1)$, so \cref{eq:commonshift} interchanges the two parity qubits.

On $V$, $I+J$ is invertible because $J$ fixes no nonzero vector there.
For $a,b\in V$, each nonzero matrix element after partial transposition has row $((I+J)a+Jb,b)$ and column $(a,Ja+(I+J)b)$.
Either index determines $a,b$ uniquely, so this factor remains a permutation.
It follows that
\begin{equation}
  \label{eq:absblock}
  |\Wop^\Gamma| = 2\Phi_2 \otimes \id_{16}, \qquad \|(|\Wop^\Gamma|)^\Gamma\|_\infty = 1.
\end{equation}
Here $\Phi_2$ projects onto $(\ket{00}+\ket{11})/\sqrt2$.
Taking the trace of $|\Wop^\Gamma|$ gives
$\|\Wop^\Gamma\|_1=32$.
The second identity in \cref{eq:absblock} follows
because transposing $2\Phi_2$ on Bob's side gives
back the swap, whose operator norm is one. A joint LOCC measurement of $\Sop$ and $\Thatop$
would also measure their product, whose two effects
$(\id\pm\Wop)/2$ would therefore be PPT.
This contradicts $\|\Wop^\Gamma\|_\infty=2$.

\topic[3]{From signs to Pauli labels}{rowreadout}
Let $G=\F_2^{2k}$, $q=|G|$, and $H_0,H_1:\F_2^m\to G$.
Alice has two registers $A_0,A_1$ of dimension $q$, so $\daux=q^2 64^m$.
The row readout is $a_0+H_0s$ and the column readout is $a_1+H_1t$, where $a_0,a_1$ are the register values and the block signs are $(-1)^{s_i}$ and $(-1)^{t_i}$.
With $\chi_u(h)=(-1)^{u\cdot h}$ and $Z(u)\ket h=\chi_u(h)\ket h$, the parity observables are
\begin{align}
  S_u &= Z(u) \otimes \id_q \otimes \bigotimes_{i=1}^m \Sop^{(H_0^{\mathsf T}u)_i}, \nonumber \\
  T_v &= \id_q \otimes Z(v) \otimes \bigotimes_{i=1}^m \Thatop^{(H_1^{\mathsf T}v)_i}. \label{eq:fullparities}
\end{align}
The row and column projectors commute and are given by
\begin{equation}
  \label{eq:inversion}
  P_h = \frac{1}{q}\sum_u \chi_u(h)S_u, \quad R_l = \frac{1}{q}\sum_v \chi_v(l)T_v.
\end{equation}
Tracing over the registers gives $\tr(S_uT_v)=\daux\delta_{u0}\delta_{v0}$.
Thus $\tr(P_hR_l)=\daux/q^2$, and summing over either label gives \cref{eq:overlap}.
For $C=0$, prepare the blocks independently and uniformly in a product eigenbasis of $\Sop$.
With signs $(-1)^{s_i}$, set $a_0=h+H_0s$ and take $a_1$ independently uniform.
This samples uniformly from the row subspace, giving $qP_h/\daux$.
Exchanging the registers and using $\Thatop,H_1$ for $C=1$ gives $qR_h/\daux$.

\topic[3]{Bounding the remainder}{fixedmaps}
Set $K_{uv}=(S_uT_v)^\Gamma$.
Let $w(u,v)$ count the sites where both exponents in \cref{eq:fullparities} are one.
On each shared site use \cref{eq:absblock}.
All other factors are unitary after partial transposition.
Thus
\begin{equation}
  \label{eq:paritybounds}
  \|K_{uv}\|_1/\daux = 2^{-w(u,v)}, \qquad \|(|K_{uv}|)^\Gamma\|_\infty = 1.
\end{equation}
Inserting \cref{eq:inversion} into \cref{eq:relation} removes the two constant parities.
With $N=q\daux$,
\begin{equation*}
  \Eop = \frac{1}{N}\sum_{h\in G}\sum_{u,v\ne0} \chi_{u+v}(h)B_h^\Gamma \otimes K_{uv}.
\end{equation*}
Take $\Fop$ to be the sum of the absolute values of these Hermitian summands, including $1/N$.
Then $\pm\Eop\le\Fop$.
Since $|B_h^\Gamma|=\id_q/d$, \cref{eq:paritybounds} gives
\begin{align}
  \tr\Fop                &= d\sum_{u,v\ne0} 2^{-w(u,v)}, \nonumber \\
  \|\Fop^\Gamma\|_\infty &\le d(q-1)^2/N \le d^5/N. \label{eq:twonorms}
\end{align}
The second estimate holds for every choice of maps.
For independent uniform binary matrices $H_0,H_1$
and fixed $u,v\ne0$, the two exponents are independent
fair bits on each site.
Choosing $m=\lceil32k/\theta\rceil$ and using
independence across sites, we obtain
\begin{equation*}
  \mathbb E\tr\Fop = d(q-1)^2(7/8)^m \le d^{5-6/\theta},
\end{equation*}
where $(7/8)^{32}<2^{-6}$ and $d=2^k$.
Fixing any realization with trace at most the mean
proves \cref{eq:error}.
Including the flag and Bell pairs, Alice has $5k+3m+1$ qubits and Bob has $k+3m$.

\end{document}